%% file: main_arXiv.tex
\documentclass[twocolumn]{article}
\usepackage{arxiv}

\usepackage[utf8]{inputenc}
\usepackage[T1]{fontenc}
\usepackage[cmex10]{amsmath}
\usepackage{amssymb}
\usepackage{amsthm}
\usepackage{amsfonts}
\usepackage{bm}
\usepackage{hyperref}
\usepackage{url}
\usepackage{booktabs}
\usepackage{float}
\usepackage{subcaption}
\usepackage{nicefrac}
\usepackage{microtype}
\usepackage{lipsum}
\usepackage{graphicx}
\usepackage[numbers]{natbib}
\usepackage{doi}
\usepackage[textsize=small]{todonotes}
\usepackage{comment}
\usepackage{IEEEtrantools}
\usepackage{enumitem}
\usepackage[numbers]{natbib}
\usepackage{orcidlink}

\usepackage{balance}

\setlist[itemize]{
  leftmargin=1.2em,
  labelsep=0.4em,
  itemsep=2pt,
  topsep=4pt
}

\usepackage{xcolor}

\definecolor{llm}{RGB}{235,242,255}
\definecolor{REPLCOLOR}{RGB}{236,255,240}
\definecolor{statecolor}{RGB}{60,60,60}
\definecolor{codecolor}{RGB}{120,60,160}
\definecolor{subrlmcolor}{RGB}{0,140,140}

\usepackage{tabularx,array}
\newcolumntype{Y}{>{\raggedright\arraybackslash}X} 
\usepackage[ruled,vlined,linesnumbered]{algorithm2e}
\usepackage{listings} 
\SetAlgoVlined
\DontPrintSemicolon

\input{math_definitions.def}

\title{PACTO: Scalable Learning-Based Coded Task Offloading in D2D-Assisted Edge Computing}

\date{}

\newif\ifuniqueAffiliation
\uniqueAffiliationtrue

\ifuniqueAffiliation 
\author{ 
    \orcidlink{0009-0002-1110-2099}\hspace{1mm}Diego Cajaraville-Aboy, 
    \orcidlink{0000-0003-1047-2143}\hspace{1mm}Ana Fernández-Vilas,
    \orcidlink{0000-0002-2367-2219}\hspace{1mm}Rebeca P. Díaz-Redondo,
    \orcidlink{0000-0002-5088-0881}\hspace{1mm}Manuel Fernández-Veiga\\
	atlanTTic -- ICLAB, Universidade de Vigo\\
	Escuela de Ingeniería de Telecomunicación, Vigo, 36310, Spain \\
	\texttt{\{dcajaraville,avilas,rebeca,mveiga\}@det.uvigo.es}
}
\else
\usepackage{authblk}

\newbox{\orcid}\sbox{\orcid}{\includegraphics[scale=0.06]{orcid.pdf}} 

\author[1]{%
	\href{https://orcid.org/0009-0002-1110-2099}{\usebox{\orcid}\hspace{1mm}Diego Cajaraville-Aboy\thanks{\texttt{dcajaraville@det.uvigo.es}}}%
}
\author[1]{%
	\href{https://orcid.org/0000-0000-0000-0000}{\usebox{\orcid}\hspace{1mm}Nombre Supervisor 1\thanks{\texttt{sup1@det.uvigo.es}}}%
}
\author[1]{%
	\href{https://orcid.org/0000-0000-0000-0000}{\usebox{\orcid}\hspace{1mm}Nombre Supervisor 2\thanks{\texttt{sup2@det.uvigo.es}}}%
}

\affil[1]{atlanTTic -- ICLAB, Universidade de Vigo, Escuela de Ingeniería de Telecomunicación, Vigo, 36310, Spain}
\fi

\renewcommand{\headeright}{}
\renewcommand{\undertitle}{}
\renewcommand{\shorttitle}{PACTO: Scalable Learning-Based Coded Task Offloading in D2D-Assisted Edge Computing}

\hypersetup{
hidelinks,
pdftitle={PACTO: Scalable Learning-Based Coded Task Offloading in D2D-Assisted Edge Computing},
pdfauthor={Diego Cajaraville-Aboy},
pdfkeywords={},
}

\begin{document}

\twocolumn[{%
\begin{@twocolumnfalse}

\maketitle

\begin{abstract}
Combining coded computation with efficient resource selection can reduce processing delays for distributed applications at the network edge, but computation placement for concurrent tasks becomes more complex as the workload and the number of devices grow. In this paper, we propose PACTO, a scalable and model-free deep reinforcement learning method for coded task offloading to efficiently distribute workloads in device-to-device (D2D)-assisted edge environments. The PACTO architecture is based on Transformer-based encoding and parallel scheduling mechanisms that shorten scheduling time while supporting large workloads and networks. We evaluate the proposal through discrete-event simulations that show how scheduling time is roughly halved for large task batches. Moreover, the PACTO policy extends to systems with up to 100 devices without size-specific retraining, while workload-distribution efficiency improves over equivalent sequential approaches and near-optimal benchmarks.
\end{abstract}


\vspace{1em}

\end{@twocolumnfalse}
}]

\section{Introduction}
\label{sec:introduction}

Artificial intelligence (AI) applications increasingly distribute computation across devices and servers to meet processing demands and limit the centralized collection of sensitive data. For instance, edge computing is a widely used approach for placing processing workloads near the devices that generate and consume data. Moreover, other techniques such as device-to-device (D2D) communications allow this approach to be extended to the device tier of the computing continuum, where devices share available resources with their peers to complement edge infrastructure and reduce dependence on remote sites~\cite{he2024multi,wang2025d2d}. In these settings, limited computing resources and unreliable connectivity motivate sharing workloads across devices and nearby edge resources~\cite{campolo2023network}. This vision fits the established direction for future 6G systems. The ITU-R IMT-2030 framework~\cite{itu2023imt2030} identifies AI and communication as a usage scenario and explicitly considers distributed training and inference, computation offloading, and the orchestration of computing resources across devices and networks.

Several mechanisms can improve distributed execution in these settings. Task offloading and resource allocation optimize how available computing and communication resources are used~\cite{chen2026task}. Coded computing provides a complementary execution mechanism that can reduce the effect of slow workers, but its benefits depend on which resources are selected and how the resulting workloads share the system. Its use has been demonstrated in distributed machine learning~\cite{yu2019lagrange} and in distributed inference, including computationally intensive operations~\cite{liu2025cocoi}. 

Therefore, deploying distributed applications in these environments requires coordinated resource selection and efficient scheduling mechanisms. Computing resources, communication quality, and workload vary across devices and over time, while workloads compete for shared resources~\cite{wang2025d2d}. Moreover, these mechanisms can help deployments meet application latency and resource requirements, especially in terms of balancing delay and energy consumption. Privacy adds different concerns since workload offloading can expose information through the transmitted data or through observable execution behavior~\cite{cajaraville2026coded}. The main challenge is to achieve efficient and scalable scheduling for coded task offloading in large systems with dynamic workloads and resources. As the number of devices and concurrent tasks grows, obtaining coordinated decisions with acceptable scheduling overhead becomes increasingly difficult due to the combinatorial nature of the problem, especially when considering sequential approaches~\cite{berto2026parco}.

To address this challenge, we propose PACTO (Parallel Autoregressive Coded Task Offloading), a model-free deep reinforcement learning (DRL) method for scalable coded task offloading in large and dynamic D2D-assisted edge computing. PACTO parallelizes task proposals to shorten schedule construction time while accounting for shared resource use and an efficient delay--energy--privacy trade-off. Moreover, its Transformer-based encoding supports varying workloads and networks without increasing the number of trainable parameters with the number of tasks or devices. We validate the proposed algorithm using discrete-event simulations. The evaluation shows faster schedule construction than an equivalent sequential policy as task batches grow, task costs close to the model-based reference, and policy reuse across the evaluated network sizes without retraining.


\section{Related Work}
\label{sec:relatedwork}

Task offloading complements local resource allocation by moving computation to neighboring devices or other computing tiers. D-CCO~\cite{wang2025d2d} combines D2D communication and edge-cloud resources using queue backlogs in a stochastic optimization scheme that considers processing waiting delay and energy consumption. D2D-MAPPO~\cite{he2024multi} studies full task offloading in D2D-assisted multi-access edge computing (MEC) environments with multi-slot scheduling. Its multi-agent proximal policy optimization (MAPPO)-based method learns device decisions under deadline constraints and adjusts which devices request or provide computing resources according to their workloads. BDQN~\cite{sun2023joint} uses a branching deep Q-network for joint offloading and resource allocation in multi-user, multi-server MEC. DGMA~\cite{chen2026task} uses graph representations of task dependencies and collaborative reinforcement learning to guide offloading in dynamic MEC networks. These mechanisms are based on sequential decisions that assign each task to a single destination one by one, whereas coded offloading requires coordinated allocation among several resources and competing tasks.

On the other hand, coded computing mitigates the impact of slow workers in offloaded systems, but its efficiency depends on worker selection and workload allocation. REDC~\cite{guo2025workload} uses rateless coding for randomly arriving matrix multiplication tasks. Queue feedback updates the estimates of worker performance, and the encoder can generate additional coded units when failures occur. The work in~\cite{kong2025thompson} uses Thompson sampling to identify fast workers with unknown processing speeds and a greedy-based algorithm to distribute the coded workload. Coded offloading extends the placement problem to combinatorial selection of helper subsets, so assignments are harder to make and can conflict when they use the same devices. This problem is addressed in~\cite{cajaraville2026coded} in a D2D network with stochastic arrivals. The authors consider a heuristic approach for coded task offloading that orders tasks by the predicted gain from offloading, updating the provisional resource state after each placement. As batches grow, more such updates are needed, and earlier placements can reserve helpers that would better serve later tasks.

Therefore, the remaining challenge is to coordinate resource selection for competing coded workloads and shared resources with low scheduling overhead in large, dynamic, and heterogeneous systems. PACTO learns these decisions and coordinates proposals for several tasks at once to reduce schedule construction time. This allows us to study both the quality of the resulting placements and the cost of constructing them.

\section{Methodology}
\label{sec:methodology}

\subsection{System Model}
\label{sec:system}

\begin{figure}[t]
    \centering
    \includegraphics[width=0.95\columnwidth]{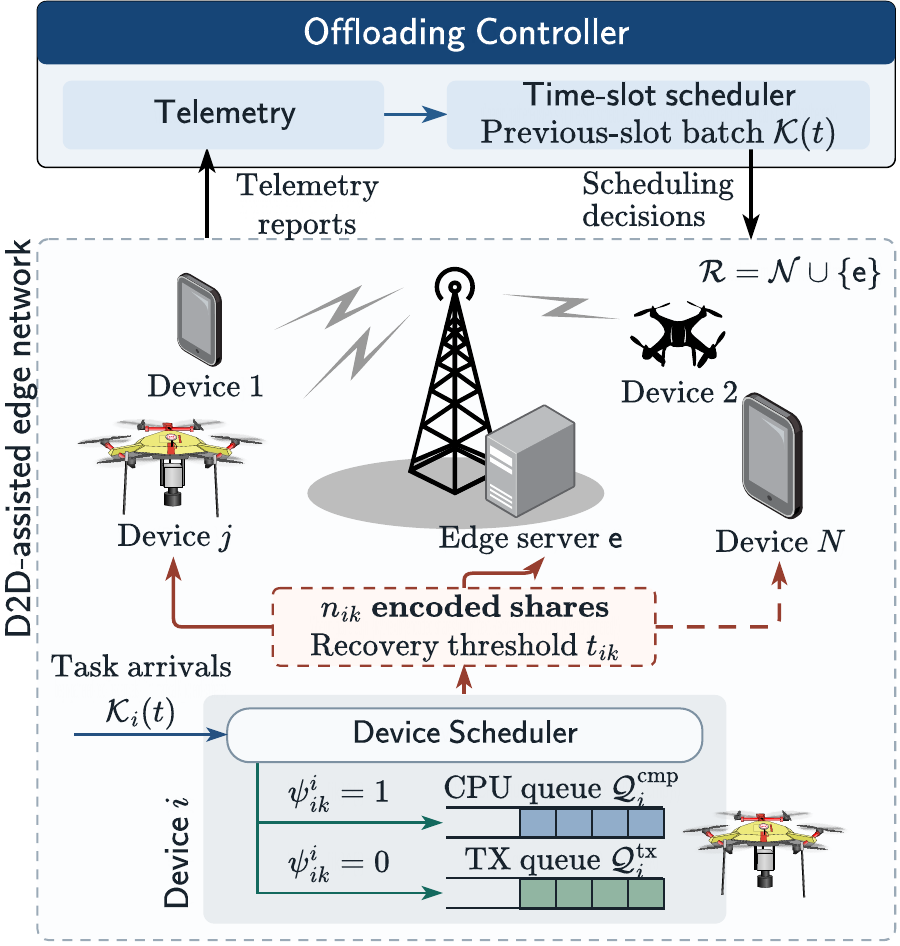}
    \caption{System model of D2D-assisted edge computing.}
    \label{fig:system}
\end{figure}

We model a D2D-assisted edge computing system with heterogeneous devices $\mathcal N=\{1,\ldots,N\}$ and a single edge server $\mathsf e$ attached to the serving base station, as shown in Figure~\ref{fig:system}. The computing resource set is $\mathcal R=\mathcal N\cup\{\mathsf e\}$. Each device can communicate with every other device and with the edge server. Only devices generate tasks: arrivals at device $i$ follow a Poisson process with rate $\lambda_i$. Each computing resource $j\in\mathcal R$ has CPU frequency $f_j$, effective switched capacitance coefficient $\kappa_j$, task-data capacity $M_j$, and a First-Come, First-Served (FCFS) single-server computation queue. Each device $i\in\mathcal N$ also maintains an FCFS single-server transmission queue. D2D links use centrally assigned orthogonal New Radio (NR) sidelink resources, while device-to-edge uploads use fixed orthogonal frequency--time reservations on a separate NR Uu carrier~\cite{nrgrid}. Each device has one transmission interface and sends to one helper at a time.

A high-level controller coordinates slots of duration $\tau$. At boundary $t\tau$, it considers the tasks requested during the previous slot, denoted by $\mathcal K_i(t)$, with network batch $\mathcal K(t)=\bigcup_{i\in\mathcal N}\mathcal K_i(t)$. The controller receives system telemetry from the devices and edge server about new and pending tasks, computing resources, and communication links. Reports include free memory, queued work, and remaining CPU and radio service times, which are used to construct the next schedule. For each task, the controller selects local execution or offloading to a subset of helpers in $\mathcal R\setminus\{i\}$.

We consider tasks consisting of linear computations over a finite field. For each task $(i,k)\in\mathcal K_i(t)$, $\ell_{ik}$ is its input size in bits and $w_{ik}$ its full workload in CPU cycles. In its Lagrange coded computing scheme, $n_{ik}$ is the number of encoded shares, $s_{ik}$ is the number of source subtasks, $t_{ik}$ is the recovery threshold, and $q_{ik}$ is the finite-field size. For coded execution, the input is divided into $s_{ik}$ subtasks and encoded into $n_{ik}$ shares. Shares are transmitted sequentially but computed in parallel after arrival at their helpers. The task output is recovered from any $t_{ik}$ completed share outputs, and remaining computations are cancelled.

\subsection{Optimization and Reinforcement Learning Model}
\label{sec:rl}

For each task, the controller chooses binary variables $\psi_{ik}^j\in\{0,1\}$, $j\in\mathcal R$. Local execution corresponds to $\psi_{ik}^i=1$. Otherwise, $\psi_{ik}^j=1$ identifies a selected helper $j\ne i$. For a coded task, the controller chooses $n_{ik}$ distinct helpers, with one share per resource.

Following the previous work~\cite{cajaraville2026coded}, our objective is to minimize the long-term task-average cost defined as
\begin{equation}
 c_{ik}=\alpha\frac{D_{ik}}{D_0}
 +(1-\alpha)\frac{E_{ik}}{E_0}+\beta \bar L_{ik},
 \label{eq:cost}
\end{equation}
which balances task completion time $D_{ik}$ and total energy consumption $E_{ik}$ of all computing resources involved in its execution, while penalizing normalized privacy leakage $\bar L_{ik}$ from offloaded shares under noisy observations (such as side-channel attacks). $\alpha\in[0,1]$ balances delay and energy objectives, $\beta\geq0$ weights privacy-leakage penalties, and $D_0,E_0>0$ are fixed linear scales to make delay and energy comparable. Privacy leakage is modeled through $\delta_{ij}$, which describes the strength of the noisy observation of a share transmitted from source $i$ and computed at helper $j$. The leakage parameters are unknown to the controller and computing resources.

\begin{figure*}[tbph]
    \centering
    \includegraphics[width=\textwidth]{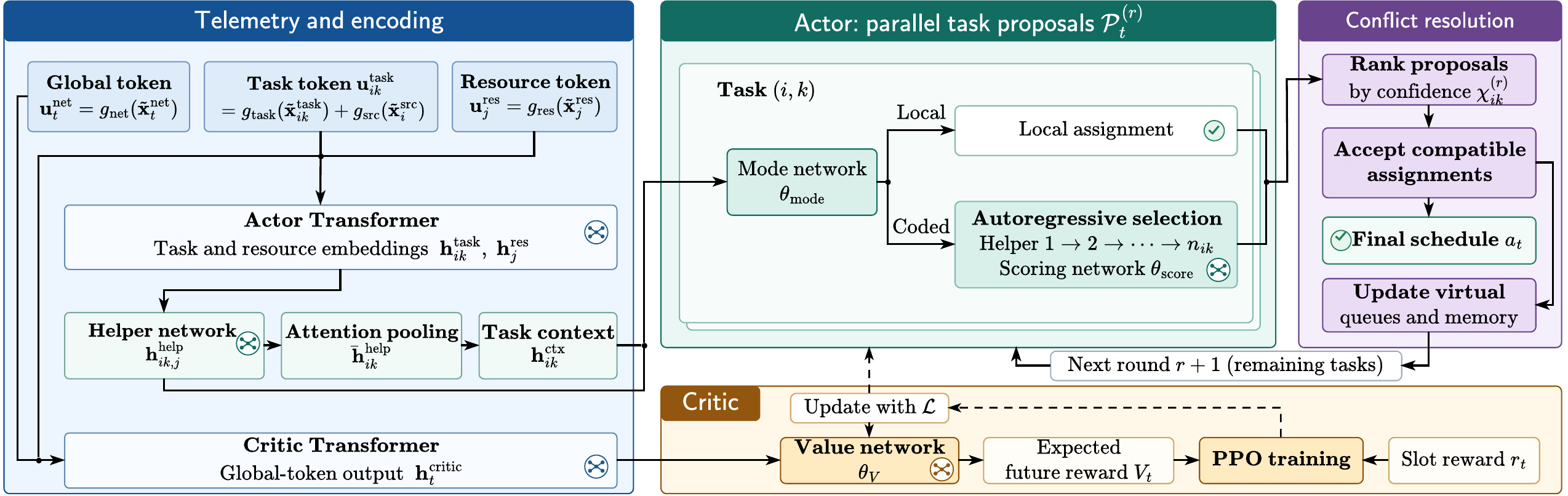}
    \caption{PACTO workflow (input encoding, parallel proposals, autoregressive helper selection, and conflict resolution).}
    \label{fig:architecture}
\end{figure*}

\subsubsection{State and Action Spaces}
We model the system dynamics as a partially observable Markov decision process. At slot $t$, the controller receives measured telemetry information and queue summaries in observation $o_t$ and chooses the network action $a_t$, which specifies the assignments and transmission orders for the batch.

We group the telemetry for each task $(i,k)$ into four vectors: $\mathbf x_{ik}^{\rm task}$ describes the task requirements and coding parameters, $\mathbf x_i^{\rm src}$ describes the source resources, $\mathbf x_j^{\rm res}$ describes the features of each available resource $j\in\mathcal R$, and $\mathbf x_{ij}^{\rm help}$ describes link features from source $i$ to helper $j$. The controller also receives the network summaries $\mathbf x_t^{\rm net}$, which include global summary information about $\mathcal K (t)$.

\subsubsection{Reward Definition}

At slot $t$, the controller assigns all tasks in $\mathcal K(t)$ together. The simulator executes one interval of duration $\tau$ and returns
\begin{equation}
    r_t=\sum_{(i,k)\in\mathcal K(t)}c_{ik}^{\rm loc}-\Delta c_t,
    \label{eq:reward}
\end{equation}
where the first term denotes the queue-free local execution costs of the new tasks, while the second term sums the actual cost incurred across the network during this interval for all tasks with unfinished work, including earlier batches. We train a policy $\pi_\theta(a_t\mid o_t)$, with parameters $\theta$, to maximize $J(\theta)=\E_{\pi_\theta}[\sum_{t=0}^{\infty}\gamma^t r_t]$, where $\gamma\in(0,1)$ is the learning discount. Each slot yields the transition $(o_t,a_t,r_t,o_{t+1})$.

\section{PACTO Algorithm}
\label{sec:pacto}

PACTO is a model-free DRL algorithm for scalable coded task offloading based on an actor--critic architecture with proximal policy optimization (PPO) training and Transformer-based encoding. Its architecture, which is illustrated in Figure~\ref{fig:architecture}, proposes parallel placements and resolves conflicts among competing tasks requesting the same helpers to shorten schedule construction, inspired by PARCO~\cite{berto2026parco}.

\subsection{Input Encoding}
\label{sec:encoding}

The actor and critic follow the same input encoding procedure with separate parameter sets. Since pending tasks may compete for the same resources, we encode tasks and resources jointly so that each representation reflects both the workload and the available capacity.

We model each pending task $(i,k)$ and each resource $j\in\mathcal R$ as one input token. We construct these tokens as
\begin{equation}
 \begin{aligned}
 \mathbf u_{ik}^{\rm task}
 &=g_{\rm task}({\mathbf x}_{ik}^{\rm task})
   +g_{\rm src}({\mathbf x}_i^{\rm src}),\\
 \mathbf u_j^{\rm res}
 &=g_{\rm res}({\mathbf x}_j^{\rm res}).
 \end{aligned}
 \label{eq:encoding}
\end{equation}
Here, $g_{\rm task}$, $g_{\rm src}$, and $g_{\rm res}$ are learnable affine projections into $\mathbb R^{48}$. We also use one standard Transformer encoder layer~\cite{vaswani2017attention}. First, it applies self-attention with four heads across all tokens and then applies a feedforward network with 104 hidden ReLU units to each token independently. The encoder outputs a 48-dimensional embedding for each task and resource, denoted by $\mathbf h_{ik}^{\rm task}$ and $\mathbf h_j^{\rm res}$, respectively.

\subsection{Actor Workflow}
\label{sec:actor}

To assess each helper's suitability for task $(i,k)$ given communication capabilities, the actor computes an embedding for each task--helper pair,
\begin{equation}
 \mathbf h_{ik,j}^{\rm help}=\phi_{\rm help}\!\left(
 \mathbf h_{ik}^{\rm task}\cat\mathbf h_j^{\rm res}
 \cat{\mathbf x}_{ij}^{\rm help};\theta_{\rm help}\right)
 \in\mathbb R^{48}.
 \label{eq:helperencoding}
\end{equation}
To compare local and coded execution, the actor uses attention pooling to summarize a variable number of helpers in a fixed-size embedding by giving greater weight to the helpers most relevant to each task. The actor combines these embeddings to form each task's context $\mathbf h_{ik}^{\rm ctx}$.

Given the task context, the mode network produces scores for local and coded execution. For an offloaded task, the actor uses autoregressive selection to choose the $n_{ik}$ distinct helpers, i.e., each helper choice depends on the helpers already chosen. Let $\mathcal{J}_{ik}^{(m)}$ be the set of helpers already selected before helper step $m$. Its representation is
\begin{equation}
 \mathbf h_{ik}^{\rm sel,(m)}=\sum_{j\in \mathcal{J}_{ik}^{(m)}}\mathbf h_{ik,j}^{\rm help}.
 \label{eq:selected}
\end{equation}

The sum describes selected resources in a permutation-invariant embedding of fixed size. For each remaining candidate, a shared scoring network computes
\begin{equation}
 \zeta_{ik,j}^{(m)}=\phi_{\rm score}\!\left(
 (\mathbf h_{ik}^{\rm ctx}\cat\mathbf h_{ik}^{\rm sel,(m)}
 \cat\mathbf h_{ik,j}^{\rm help});\theta_{\rm score}\right).
 \label{eq:score}
\end{equation}
During training, mode and helper choices are sampled from their categorical distributions. During evaluation, each choice uses the highest-probability valid option. Helper embeddings stay fixed within one task's helper steps, and only its selected-helper sum and feasibility mask change.

\subsection{Parallel Scheduling and Conflict Resolution}
\label{sec:parallel}

In each scheduling round $r$, every pending task $(i,k)$ proposes a complete assignment $\widehat a_{ik}^{(r)}$ from the same input embeddings. The controller sorts proposals in decreasing order of a confidence-based priority rule
\begin{equation}
 \chi_{ik}^{(r)}=\frac{\log p_\theta(\widehat a_{ik}^{(r)}\mid o_{ik}^{(r)})}{1+(1-\psi_{ik}^{i,(r)})n_{ik}}.
 \label{eq:priority}
\end{equation}
These scores are nonpositive, so a larger score, closer to zero, means greater policy confidence. The denominator averages the log probabilities over the mode and helper choices to avoid giving a lower priority to a coded assignment only because it requires more choices. Ties are broken uniformly at random.

A proposal is accepted as a whole if its source and helper memory fit and its queues do not overlap with those already reserved in that round. The controller reserves memory and queues virtually for each accepted assignment. Tasks that are not accepted propose again in the next round using updated memory and waiting estimates. Scheduling rounds within a slot do not advance physical time.

\subsection{Centralized Critic and PPO Training}
\label{sec:critic}

The centralized critic estimates one value per physical slot from all tasks and resources in the network. The critic uses an independent standard Transformer encoder to learn embeddings specifically for predicting future rewards. To summarize a variable number of tasks and resources in one embedding, the critic generates a global token by applying a learnable affine projection $g_{\rm net}$ to the four network summaries in $\mathbf x_t^{\rm net}$. A value network with one 64-unit ReLU hidden layer maps the global token's output embedding to the scalar estimate $V_t$.

Training follows PPO~\cite{schulman2017proximal} with standard generalized advantage estimation (GAE), computed from consecutive slot transitions defined in Subsection~\ref{sec:rl}. All placements in a slot share the same advantage.

\subsection{Scheduling Time Complexity}
\label{sec:complexity}

In each round, PACTO encodes the pending tasks and helpers, proposes placements, resolves conflicts, and updates virtual resources. For fixed helper count, share count, and network width, self-attention dominates encoding with $\mathcal O(k_r^2)$ operations for $k_r$ pending tasks in round $r$. Updating resources costs $\mathcal O(k)$ for a batch of $k$ tasks. Over $h$ rounds, scheduling costs $\mathcal O(\sum_{r=1}^{h} k_r^2+hk)$, or $\mathcal O(k^3)$ in the worst case since each round removes at least one pending task.

\section{Experimental Setup}
\label{sec:setup}

We implement the system in a Python discrete-event simulator to validate threshold recovery and memory contention as model-free events. Table~\ref{tab:configuration} summarizes the system and workload parameters. We simulate mobility with devices following a random waypoint model within the deployment area and a base station with a co-located edge server at the center of the deployment area.

\begin{table}[t]
\centering
\caption{Default system and workload hyperparameters.}
\label{tab:configuration}
\fontsize{8}{9.5}\selectfont
\setlength{\tabcolsep}{2pt}
\renewcommand{\arraystretch}{1.08}
\begin{tabularx}{\columnwidth}{@{}Y l@{}}
\toprule
\textbf{Notation/parameter} & \textbf{Default value}\\\midrule
$N$ & $50$\\
$\tau$ & $0.25$ s\\
$(f_i,\kappa_i,\lambda_i)$, Requester ($15\%$) & $(1\text{ GHz},4\times10^{-28},0.2\text{ s}^{-1})$\\
$(f_i,\kappa_i,\lambda_i)$, Balanced ($65\%$) & $(2\text{ GHz},3\times10^{-29},0.1\text{ s}^{-1})$\\
$(f_i,\kappa_i,\lambda_i)$, Helper ($20\%$) & $(3\text{ GHz},2\times10^{-29},0.01\text{ s}^{-1})$\\
$f_{\mathsf e},\kappa_{\mathsf e}$ & $4$ GHz, $2\times10^{-30}$\\
$M_i,M_{\mathsf e}$ & $32$ Mbits, $128$ Mbits\\
\midrule
$\ell_{ik}$ (Mbits), $w_{ik}/\ell_{ik}$ (cycles/bit) & $\{1,2,3\}$, $\{500,1000,1500\}$\\
$(n_{ik},s_{ik},t_{ik})$ & $\{(5,2,3),(4,2,3),(5,3,4),(6,4,5)\}$\\
$\delta_{ij}$, $\delta_{i \mathsf e}$ & $\{10^{-8},10^{-6},10^{-4}\}$, $10^{-2}$\\
$\alpha,\beta$ & $0.5,0.02$\\
$D_0,E_0$ & $1$ s, $0.4$ J\\
\bottomrule
\end{tabularx}
\end{table}

PPO training runs for 30,000 training slots across four independent simulation environments, where each environment runs episodes of 3,000 arrival slots. A new scenario is generated at the beginning of each episode, with different device profiles and mobility trajectories. Every 1,000 training slots, the policy is updated using transitions collected from each environment with fixed policy parameters. The trained policy is tested over 3,000 arrival slots in ten independent scenarios.

We compare PACTO with the methods below under the same workload and execution model.
\begin{itemize}[leftmargin=*]
\item \textbf{Heuristic}~\cite{cajaraville2026coded} is a model-based solver for coded task offloading. Near-optimal per-slot performance was observed empirically in small networks, making it a model-based performance benchmark for the learned policies.
\item \textbf{BDQN}~\cite{sun2023joint} is adapted to coded task offloading using multilayer perceptron (MLP) encoders. Mode and share-position branches select local execution or distinct coded helpers jointly across $\mathcal K(t)$ sequentially. Training uses Double Q-learning, prioritized replay, and PACTO's reward.
\item \textbf{SEQ-PACTO} retains PACTO's workflow but assigns tasks sequentially in arrival order. This comparison isolates the effect of coordinated parallel task proposals.
\item \textbf{Local, Random, and Offload-only} enforce local, random, and full-offloading executions, respectively.
\end{itemize}

\section{Results and Discussion}
\label{sec:results}

\subsection{PACTO Performance}
\label{sec:results_learning}

\begin{figure*}[!t]
    \centering
    \includegraphics[width=\textwidth]{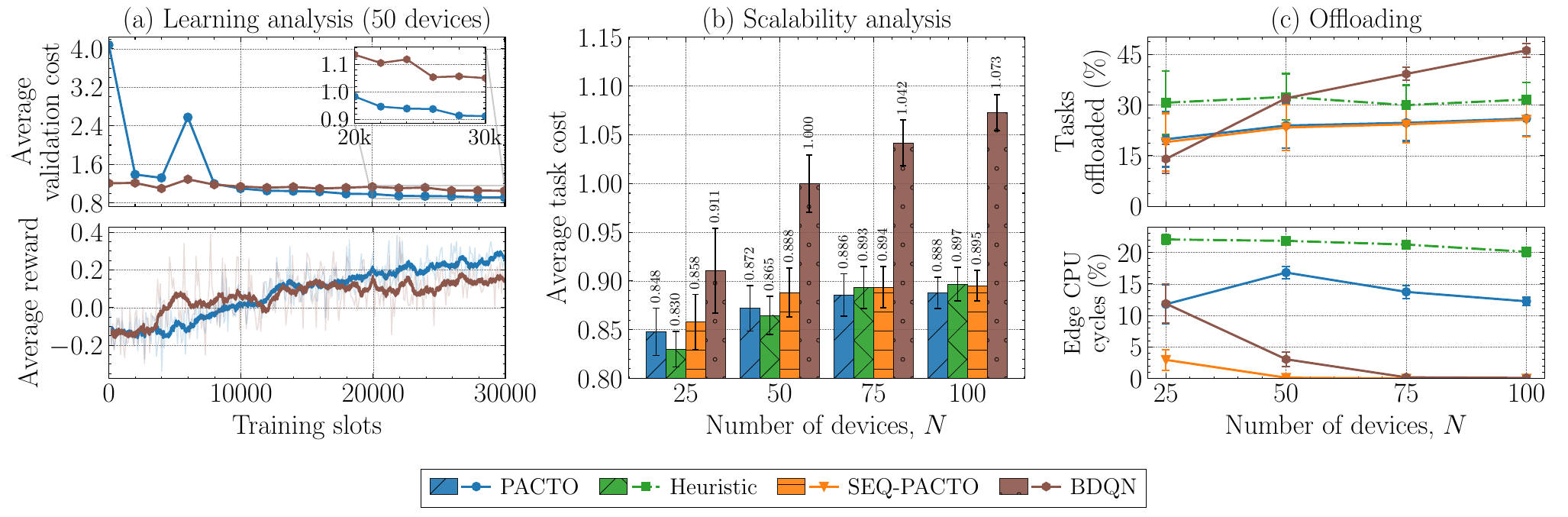}
    \caption{PACTO learning validation and scalability analysis across different network sizes.}
    \label{fig:performance}
\end{figure*}

Before comparing solvers, we assess whether the proposed reward enables PACTO to learn placements that reduce task cost. The upper panel of Figure~\ref{fig:performance}(a) shows that PACTO's mean validation cost decreases from $4.08$ to $0.912$, below BDQN's minimum of $1.050$. In the lower panel, PACTO's average training reward becomes positive around slot $10{,}000$ and remains positive thereafter, ending above BDQN's. The increase in reward, together with the lower validation cost, shows that the learned placements yield savings even when accounting for the workload left in the queues.

\begin{table}[t]
\centering
\caption{System performance comparison with $N=50$.}
\label{tab:pacto_paper_performance}
\fontsize{8}{9.5}\selectfont
\setlength{\tabcolsep}{2pt}\renewcommand{\arraystretch}{1.08}
\begin{tabular}{@{}lr@{\,${}\pm{}$\,}lr@{\,${}\pm{}$\,}lr@{\,${}\pm{}$\,}l@{}}\toprule
\textbf{Solver} & \multicolumn{2}{c}{\textbf{Task cost}} & \multicolumn{2}{c}{\textbf{Delay (s)}} & \multicolumn{2}{c}{\textbf{Energy (J)}}\\\midrule
PACTO & $0.872$ & $0.023$ & $1.030$ & $0.019$ & $\mathbf{0.283}$ & $\mathbf{0.012}$\\
Heuristic & $\mathbf{0.865}$ & $\mathbf{0.019}$ & $\mathbf{0.947}$ & $\mathbf{0.013}$ & $0.309$ & $0.012$\\
SEQ-PACTO & $0.888$ & $0.025$ & $1.037$ & $0.016$ & $0.293$ & $0.015$\\
BDQN & $1.000$ & $0.030$ & $1.015$ & $0.030$ & $0.390$ & $0.012$\\
Local & $1.175$ & $0.115$ & $1.449$ & $0.132$ & $0.361$ & $0.040$\\
Random & $1.190$ & $0.073$ & $1.227$ & $0.070$ & $0.456$ & $0.031$\\
Offload-only & $1.290$ & $0.049$ & $1.150$ & $0.036$ & $0.561$ & $0.027$\\
\bottomrule
\end{tabular}
\end{table}

In Table~\ref{tab:pacto_paper_performance}, PACTO achieves a mean task cost only $0.84\%$ above that of the near-optimal heuristic solver. Heuristic achieves the shortest mean delay, whereas PACTO consumes the least energy per task among the methods considered. In particular, PACTO reduces energy consumption by $8.5\%$ compared with Heuristic at the expense of an $8.8\%$ increase in delay.

Compared with SEQ-PACTO, PACTO reduces both mean delay and energy consumption, yielding a $1.8\%$ reduction in task cost. Both solvers share the same learning architecture and reward, so the comparison isolates the effect of parallel scheduling and conflict resolution. PACTO also reduces the mean cost by $12.8\%$ compared with BDQN, although BDQN achieves a slightly shorter mean delay.

The comparison with Local illustrates the benefit of coded offloading since PACTO reduces mean delay by $28.9\%$ and energy consumption by $21.7\%$. This is because tasks that would wait at a busy source can use several available CPUs and finish as soon as enough helpers return their results. Both Random and Offload-only shorten the delay compared with Local but increase energy consumption and overall task cost. Therefore, the gains depend not only on deciding when to offload but also on which helpers to select.

In Figure~\ref{fig:performance}(b), we vary $N$ from $25$ to $100$ while keeping the deployment area and the arrival rates per device profile fixed. We reuse the frozen policies trained with $N=50$ without retraining. Heuristic achieves the lowest mean cost at $N=25$ and $50$, while PACTO slightly improves on Heuristic at $N=75$ and $100$. At every size, PACTO achieves a lower mean task cost than SEQ-PACTO and BDQN. PACTO's actor applies the same scoring function to each candidate and pools the helper embeddings into a fixed-size vector, so the number of candidates can vary with $N$ while the trained parameters remain fixed.

Finally, in Figure~\ref{fig:performance}(c), as $N$ increases from $25$ to $100$, the fraction of tasks offloaded grows slightly from about $20\%$ to $26\%$ for PACTO, while Heuristic offloads about $30$--$32\%$ of the tasks. This is because offloading fewer tasks limits the energy spent on transmissions and redundant computation, but leaves more work at the sources. At $N=100$, D2D helpers execute about $88\%$ of PACTO's offloaded CPU cycles, with the rest executed at the edge. This means that PACTO effectively utilizes the available computing resources, not only the edge. For BDQN, the edge share falls below $1\%$ for $N\geq75$, which may partly explain its higher energy consumption given the lower energy per cycle at the edge (in Table~\ref{tab:configuration}).

\subsection{Discussion on Parallel Scheduling}
\label{sec:results_parallel}

\begin{table}[t]
\centering
\caption{Scheduling time comparison by number of tasks.}
\label{tab:pacto_paper_scheduling}
\footnotesize
\setlength{\tabcolsep}{2pt}\renewcommand{\arraystretch}{1.08}
\begin{tabular}{@{}crrrr@{}}\toprule
& \multicolumn{2}{c}{\textbf{Time (ms)}} & \multicolumn{2}{c}{\textbf{Rounds}}\\
\cmidrule(lr){2-3}\cmidrule(l){4-5}
\textbf{Tasks} & \textbf{PACTO} & \textbf{SEQ-PACTO} & \textbf{PACTO} & \textbf{SEQ-PACTO}\\\midrule
1 & $37.94\pm0.43$ & $\mathbf{37.76}\pm\mathbf{0.40}$ & $1.00$ & $1.00$\\
2 & $\mathbf{42.31}\pm\mathbf{4.10}$ & $59.31\pm0.89$ & $1.11$ & $2.00$\\
3 & $\mathbf{46.91}\pm\mathbf{3.24}$ & $80.36\pm0.51$ & $1.29$ & $3.00$\\
4 & $\mathbf{52.94}\pm\mathbf{4.43}$ & $102.52\pm1.36$ & $1.51$ & $4.00$\\
5+ & $\mathbf{56.80}\pm\mathbf{7.90}$ & $129.39\pm2.99$ & $1.61$ & $5.19$\\
\bottomrule
\end{tabular}
\end{table}

Table~\ref{tab:pacto_paper_scheduling} compares PACTO and SEQ-PACTO on the same sampled slot states, grouped by the number of pending tasks. With one task, both require one round and about $38$~ms. The gap widens with batch size. With five or more tasks, mean scheduling time reaches $129.39$~ms for SEQ-PACTO and only $56.80$~ms for PACTO, with a mean paired speedup of $2.47\times$. In these batches, PACTO rejects proposals in $45\%$ of the snapshots. Nevertheless, PACTO needs only $1.61$ rounds on average compared with $5.19$ for SEQ-PACTO, explaining the time savings. SEQ-PACTO updates the virtual resources and recomputes embeddings after each placement, whereas all pending tasks in PACTO share one encoder pass per round.

\section{Conclusions and Future Work}
\label{sec:conclusions}

This work presented a scalable and model-free solution for coded task offloading in heterogeneous D2D-assisted edge computing. PACTO learns from system telemetry and execution feedback to balance task delay, energy consumption, and privacy leakage from coded payloads. It combines Transformer-based encoders, parallel task proposals, autoregressive helper selection, and contention-aware coordination to shorten schedule construction while accounting for shared resources.

Discrete-event simulations support three main conclusions. First, coordinated parallel scheduling reduces decision time while preserving or improving placement quality relative to sequential scheduling, with the greatest benefit for larger task batches. Second, the learned PACTO policy achieves task costs close to the model-based benchmark across the evaluated system sizes without retraining. Finally, PACTO consumes the least energy per task among the methods considered, while Heuristic achieves the shortest mean delay.

Future work will extend PACTO to multi-agent scheduling so that devices can place their own tasks while coordinating access to shared helpers. We will also study joint computation and communication scheduling. Coordinating task placement with radio allocation could reduce the time that coded shares spend waiting for transmission.

\section*{Acknowledgment}

This work was supported by the grant PID2023-148716OB-C31 funded by MCIU/AEI/10.13039/501100011033 (DISCOVERY project). Additionally, it has been funded by the Galician Regional Government under project ED431B 2024/41 (GPC).

\balance
\input{./arxiv_refs.bbl}

\end{document}